\documentclass[a4paper,conference]{IEEEtran}
 \usepackage{graphicx} 
 \usepackage[cmex10]{amsmath} 
 \usepackage{amssymb,verbatim}

\begin{document}
%
\title{%
 Quantum estimation theory with quantum noise control Part II - A design of co-rotating quantum matched filter -\\
}

\author{
\IEEEauthorblockN{ Osamu Hirota$^{1}$, Genta Masada$^{1}$, Masaki Sohma$^{1}$ \\}
\IEEEauthorblockA{
1. Quantum ICT Research Institute, Tamagawa University\\
6-1-1, Tamagawa-gakuen, Machida, Tokyo 194-8610, Japan\\
{\footnotesize\tt E-mail: hirota@lab.tamagawa.ac.jp, 060607@eve.tamagawa.ac.jp, sohma@eng.tamagawa.ac.jp} \vspace*{-2.64ex}}
}

\maketitle

\begin{abstract}
The application of quantum estimation theory from the perspective of communication theory is crucial for the design of practical systems. 
In this context, factors such as energy, latency, and system complexity are taken into account as physical constraints. 
The primary objective should be to determine the quantum gain achievable under these constraints. In our previous paper, 
we established the fundamental conditions—such as those required to reach the theoretical limit for optical phase estimation 
based on squeezed vacuum state using a single-shot measurement. This paper presents a concrete example that realizes such a scheme.

\end{abstract}

%
\IEEEpeerreviewmaketitle

\section{\textbf{Introduction}}

Quantum estimation theory, a key branch of quantum Shannon information theory [1], emerged as a field of study in the 1970s [2,3,4,5,6]. 
Today, it is actively researched as a theoretical framework for the design of physical experimental apparatus and sensors. 
It holds particular promise for enhancing the performance of systems such as gravitational-wave detectors and sensors for autonomous driving.

However, in theories that leverage quantum effects, physical constraints—which are critical for performance evaluation—have historically received insufficient
 attention. For new theory-driven discoveries to be implemented in the real world, the performance must be assessed within the context of 
 the physical constraints inherent  to a given system. Specifically, optimality should be analyzed by accounting for constraints such as signal energy 
 and time delay.
Our research has focused on the problem of optical phase estimation using squeezed states. We have investigated methodologies for achieving 
the theoretical limit of estimation error under energy constraints, specifically within the framework of "one-shot" measurement systems 
(i.e., systems without time delay).

In our previous paper [7], we identified the fundamental structure of a one-shot system capable of reaching the theoretical limit for phase estimation. 
This approach utilizes a phase-estimation receiver based on a co-rotating quantum template, 
which we have termed a "co-rotating quantum matched-filter receiver." Furthermore, we established the conditions under which this system can surpass 
the performance of conventional methods.

This paper explores potential methodologies for realizing these optimal conditions—a topic identified as a key area for further investigation in our previous work.

\section{\textbf{Bound of Monras-Olivares-Paris}}
The problem of estimating the phase shift of light has been the subject of various proposed methodologies and discussions. 
Here, we denote a survey on the theoretical limits of methods that utilize a squeezed vacuum state.

Monras [8] and  Olivares-Paris [9] have discussed the important properties of the estimation bound of optical phase by using the squeezed vacuum state.
A squeezed vacuum state is denoted as follows:
\begin{equation}
| 0 ; \xi > =S(\xi)|0>
\end{equation}
where $\xi = z e^{2i\phi}$.
The quantum state with phase shift as a signal for the squeezed vacuum state is 
described by $V(\theta)$ as follows:
\begin{equation}
V(\theta) S(\xi)|0><0| S(\xi)^{\dagger}V^{\dagger}(\theta)
\end{equation}
where $V(\theta)$ is a phase shift operator.

They concluded that the ideal value for the phase estimation bound is as follows.

\begin{subequations}
\begin{equation}
\Delta \theta^2  \times \Delta G^2 \ge \frac{1}{F}
\end{equation}
\begin{equation}
\Delta G^2\sim \frac{1}{2}\sinh^2 (2z)
\end{equation}
\end{subequations}
where $F$ is a scaling constant which depends on the definition. Thus, the phase estimation bound is 
\begin{equation}
Var {\hat \theta}= \frac{2}{F\sinh^2 2z}\cong \frac{2}{F} e^{-4z}, \quad z \gg 1, \quad \forall \theta
\end{equation}
This is called Monras- Olivares-Paris bound.

In general, it is important to discuss the methodology for realizing the aforementioned bound.
This becomes possible only through the measurement of the complex amplitude of light. They also investigated various optical reception schemes. 
Their fundamental results are as follows.

Here one can consider the homodyne receiver to obtain the practical scheme of the estimation of $\theta$.
Olivares-Paris  investigated the use of a homodyne receiver as a specific method to achieve the Monras bound. 
then they showed
\begin{subequations}
\begin{equation}
Var {\hat \theta} = \frac{8({\sigma^2_{\theta}})^2}{\sinh^2 2z \sin^2  2\theta} 
\end{equation}
\begin{equation}
\sigma^2_{\theta}=\frac{1}{4}[ e^{-2z} \cos^2 \theta + e^{2z} \sin^2 \theta]
 \end{equation}
 \end{subequations}

When $z=-\frac{1}{2}\log(tan(\theta))$, the above is 
\begin{equation}
Var {\hat \theta} = \frac{1}{2\sinh^2 2z} = \frac{1}{2} \tan^2 2\theta,
\end{equation}
Thus, to bring Eq(5a) closer to the form of Eq(4), strict conditions on $z$ or the signal phase are necessary.

On the other hand,  if the conventional heterodyne is adopted, they showed that  the estimation bound is given as follows:
\begin{equation}
Var({\hat \theta})  =\frac{1}{4\sinh^2 z} \cong  e^{-2z}, \quad  : z \gg 1, \quad  0 \le  \theta <\pi
\end{equation}
Also they discussed the detailed comparison between homodyne and heterodyne measurements [9].\\

Meanwhile, various methodologies have been proposed for achieving the theoretical limit for an arbitrary phase [10, 11]. 
In this context, we recently discussed an approach that attains this theoretical limit through an one shot measurement. 
In the following section, we will describe one such method in detail.

\section{\textbf{Performance based on generalized heterodyne POVM with automatic control}}
In this section, we survey the theory of phase estimation bound based on generalized heterodyne POVMs with signal dependence, 
as proposed in a previous paper 7].

\subsection{\textbf{Basis of generalized heterodyne POVM }}
The theory of generalized heterodyne POVMs was defined in 1977 by one of the present authors [6], and has been discussed in detail in a previous paper. 
Here, we will refer to that discussion.
Here the generalized heterodayne POVM is denoted as follows [1,6] :
\begin{eqnarray}
&& {\bf T}^{\tau}({\bf g})=\exp\{\frac{z}{2}({\bf a}^2 - {{\bf a}^{\dagger}}^2)\} \\
&&{\bf T}^{\tau}({\bf g}){\bf a} {{\bf T}^{\tau}}^{\dagger}({\bf g})=\mu {\bf a} + \nu {\bf a}^{\dagger} \equiv {\bf b}\\
&& |\alpha_{\tau} > = | 0 >, \quad |\mu|^2 - |\nu|^2=1  \nonumber
\end{eqnarray}
where $ |\alpha_{\tau} > = | 0 >, \quad |\mu|^2 - |\nu|^2=1$. 
Then the following state is the ideal generalized coherent state.
\begin{eqnarray}
&&{\bf b} |\beta, \mu, \nu > = \beta |\beta, \mu, \nu > \\
&&{\bf T}^{\tau}({\bf g}) |0 > = |0, \mu, \nu >
\end{eqnarray}
where $\beta = \mu \alpha + \nu \alpha^*=x_{c(M)} + i x_{s(M)}$. 
The above state is the minimum uncertainty state for $x_{c(M)}$ and $x_{s(M)}$ when $\mu$ and $\nu$ are the real as 
\begin{equation}
\mu=\frac{\lambda +1}{\sqrt {2\lambda +1}}, \quad \nu= \frac{\lambda}{\sqrt {2\lambda +1}}
\end{equation}
where $ 0 \le \lambda \le \infty $. 
Then a generalized heterodyne POVM as the measurement projector  is defined  as follows:
\begin{equation}
d\Pi(x_{c(M)}, x_{s(M)}) = |\beta, \mu, \nu ><\beta, \mu, \nu |d^2\beta/\pi
\end{equation}
The final measurement probablity density is given by 
\begin{equation}
P(x_c, x_s)=Tr \rho_S d\Pi (x_{c(M)}, x_{s(M)})
\end{equation}
The above non orthogonal projector provides a control of the balance of excessive noise due to simultaneous measurement by 
the parameter $\lambda$. 

When the probe state is a squeezed vacuum state, the probability density of the simultaneous measurement of the complex amplitude is given by 
\begin{eqnarray} 
&&P(x_c, x_s) =\nonumber \\
&&Tr V(\theta) S(\xi)|0><0| S(\xi)^{\dagger}V^{\dagger}(\theta)d\Pi(x_{c(M)}, x_{s(M)}) 
\end{eqnarray}

 The conditional probability density is given by two dimensional Gauss distribution.
The total covariance matrix at the initial stage is given by 
 \begin{eqnarray}
\Sigma_T(\theta=0)&=& \Sigma_T(0)=\Sigma_S(0) + \Sigma_M(0) \nonumber \\
&=&\begin{bmatrix} \sigma^2_{sq(c )}&0 \\ 0 & \sigma^2_{sq(s )}\end{bmatrix}+\frac{1}{4}\begin{bmatrix} T_{qm} 
&0 \\ 0& \frac{1}{T_{qm}}\end{bmatrix}
\end{eqnarray}
 where
 \begin{subequations}
 \begin{equation}
\sigma_{sq(c)}^2 = \frac{1}{4}e^{\pm 2z_s} 
\end{equation}
\begin{equation}
\sigma^2_{sq(s)}=\frac{1}{4}e^{\mp 2z_s}  
\end{equation}
\begin{equation}
T_{qm}=2\lambda +1
\end{equation}
\end{subequations}

In the conventional model,  the effect of phase rotation is given by
 \begin{equation}
\Sigma_T(\theta)=U_S(\theta) \Sigma_S(0)  U_S(\theta)^T + \Sigma_M(0)
\end{equation}
where $U_S(\theta)$ is a rotation matrix.
The generalized heterodyne POVM allows for the control of the balance of quantum noise characteristics and 
the orientation of the ellipse axes through the manipulation of the quantum state of the ancillary system.

\subsection{\textbf{Co-rotating quantum mached filter receiver }}
To reach the limits of phase estimation using squeezed states, Hirota-Sohma proposed a scheme called a co-rotating quantum matched-filter receiver.
The proposed model is presented below.

First, we assume that the measurement probability distribution for a generalized heterodyne POVM is expressed as two mode system.
\begin{equation}
P(x_c, x_s) =Tr \rho_S \otimes \rho_M
\end{equation}
where $\rho_M= |\beta, \mu, \nu ><\beta, \mu, \nu |$. In other words, a generalized heterodyne POVM can be regarded as an auxiliary quantum state.

Let us show the mathematical model of the co-rotating quantum mached filter receiver proposed in the previous paper [7].
The system is set such that the auxiliary quantum state for realizing generalized heterodyne quantum noise control is supplied through 
the same channel as the signal (Fig.1). In this case, the effect of phase rotation due to the signal is as follows.
\begin{equation}
V_S(\theta) \rho_S V^{\dagger}_S(\theta)\otimes V_M(\theta) \rho_M V_M^{\dagger}(\theta)
\end{equation}
where $V_S(\theta)$ and $V_M(\theta)$ are the phase shift operator for a signal and an  auxiliary quantum state in the phase shift coding in the Fig 1,
 respectively.

An auxiliary quantum state $V_M(\theta) \rho_M V_M(\theta)^{\dagger}$ is used as an ancilla quantum state in a generalized heterodyne receiver.
At that time, suppose the covariance of the measured probability distribution has the following properties.
 \begin{equation}
\Sigma_T(\theta)= U_S(\theta) (\Sigma_S(0) +\Sigma_M(0))U_S(\theta)^T
\end{equation}
This is called Hirota-Sohma condition for exceeding the bound based on the standard method.

Since the eigenvalues of the total covariance matrix are independent of the phase, the Fisher information is given  by only rotation of  axes as follows:
\begin{equation}
J(\theta) =  \frac{((\sigma^2_{sq(c)} +1/4T_{qm})- (\sigma^2_{sq(s)} + 1/(4T_{qm}))^2}
{(\sigma^2_{sq(c)}+ T_{qm} /4)(\sigma^2_{sq(s)} + 1/(4T_{qm}))}
\end{equation}

In this case, one should prepare an auxiliary quantum state that is also a squeezed state characterized by the same squeezing parameter. 
Hence, we set that the control parameters are 
\begin{equation}
T_{qm}/4=\sigma_{sq(c)}^2 \quad and \quad 1/(4T_{qm})=\sigma_{sq(s)}^2
\end{equation}
This is called the mached condition in the co-rotating quantum mached filter receiver.

As a result, it  achieves the following bound in the case of $z \gg 1$.
\begin{equation}
Var ({\hat \theta})   \cong e^{-4z}, \quad \forall \theta \in [0, \pi)
\end{equation}

This result implies that the performance of the bound  is achieved due to  the covariances of the anisotropic noise in the signal and 
in the measurement system work together to enhance phase sensitivity. 
This can be attributed to the synergistic effect of dual anisotropic noise in a system configured using generalized heterodyning that involves 
synchronized rotation of two quantum states. 

However, in the conclusion of the previous paper, it was noted that the method for constructing such a generalized heterodyne remains undetermined 
and is an open question. In the next section, we will discuss an example of how this can be realized.

\begin{figure}
\centering{\includegraphics[width=8cm]{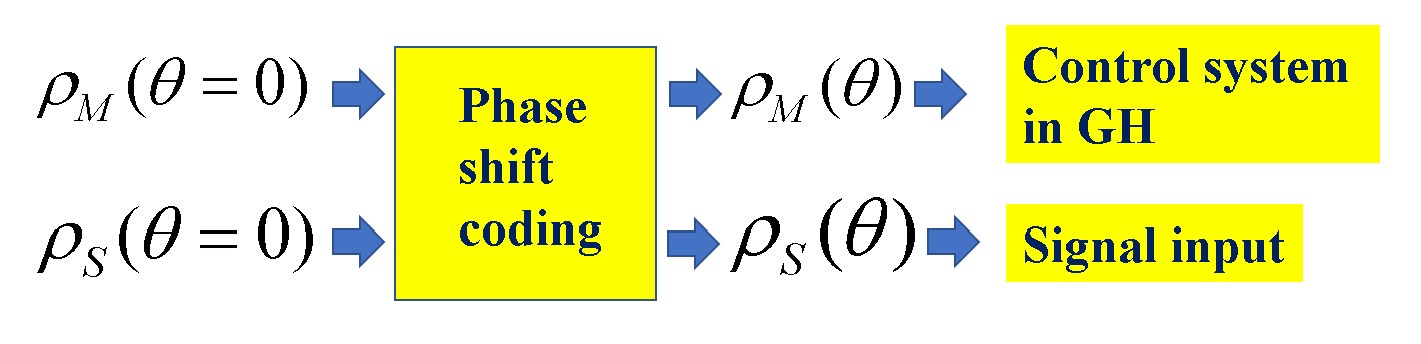}}
\caption{\textbf {Framework for auto quantum noise control. GH is the generalized heterodyne. This is an application of a technique
 that realizes the projection of signal states via generalized POVMs in a two-mode format. However, the quantum states of the two modes employed therein 
 are encoded simultaneously.}}
\end{figure}

\section{\textbf{System design of co-rotating quantum mached filter receiver }}

\subsubsection{\textbf{Design concept}}
For a generalized heterodyne POVM to achieve the theoretical limit, the properties of the covariance of the measurement probabilities
—as required by the Hirota-Sohma condition—must be given by equation (21).
Therefore, the problem lies in finding a configuration that satisfies the aforementioned requirements, using a receiver composed of two squeezed states
—interlinked by a modulator—where one serves as the signal and the other as an auxiliary component.
Potential candidates for such a system include Personick’s "image-mode" theory for the simultaneous measurement of complex amplitudes [12]
 or the "General-dyne" scheme, which employs two homodyne detection systems [13].
 
 In this section, we adopt a realization scheme of the generalized heterodyne POVM so called ``General-dyne". 
 An example of the overall configuration is shown in Figure 2.
 The input quantum states to the modulator that applies a phase shift are as follows.
 \begin{subequations}
 \begin{equation}
 \rho_S(0)=|0; \xi_S>< 0; \xi_S |, \quad   \rho_M(0)=|0; \xi_M>< 0; \xi_M |  
 \end{equation}
 \begin{equation}
|0; \xi_S> =S_S(\xi_S) | 0 >, \quad  |0; \xi_M> =S_M(\xi_M) | 0 >
\end{equation}
\end{subequations}
 where $\xi_S = z_S e^{-2i\phi_S}$,  $\xi_M = z_M e^{-2i\phi_M}$.
In this case, when the auxiliary quantum state functions as a POVM, it has the effect of inducing a rotation of the signal system in the direction opposite 
to the rotation applied to the auxiliary state itself.
Therefore, we adopt a system in which the modulation circuit reverses the phase rotation between the signal component and the auxiliary component 
for the same  information (Fig. 2).\\
 
 \subsubsection{\textbf{Theoretical background of system}}
 In this section, we give the mathematical description of our model.
 According to Naimark's theorem [13], a POVM using the quantum state of an auxiliary system can be expressed as follows [15,16]:
 \begin{equation}
 \Pi(\beta)=D(\beta) \rho^T_M(\theta) D^{\dagger}(\beta)
 \end{equation}
 Here, the auxiliary state becomes $\rho_M(\theta)$ from $\rho^T_M(\theta)$, where 
 \begin{equation}
\rho^T_M(\theta)=  | 0; z_M, -\theta >< 0; z_M, -\theta | = \rho_M(-\theta)
 \end{equation}
 From Eq(24), Eq(25), the covariance based on POVM is transposed. That is, the total covariance matrix for the measurement probability becomes
 \begin{eqnarray}
 \Sigma_T(\theta) &=&U_S(\theta) \Sigma_S(0) U_S(\theta) ^T \nonumber \\
 &+&  U_M(-\theta) \Sigma_M(0) U_M(-\theta) ^T
 \end{eqnarray}
Thus, the modulators for the signal system and the auxiliary system rotate in opposite directions.

 To obtain the Hirota-Sohma condition, we set $V_M(\theta) = V_S(-\theta)$. Consequently, $U_M(-\theta)$ becomes $U_S(\theta)$.
 Thus, the effective rotation of the total covariance on a POVM becomes as follows:
 \begin{equation}
 \Sigma_T(\theta)=U_S(\theta)(\Sigma_S(0) +\Sigma_M(0) )U_S(\theta)^T
 \end{equation}

\begin{figure}
\centering{\includegraphics[width=9cm]{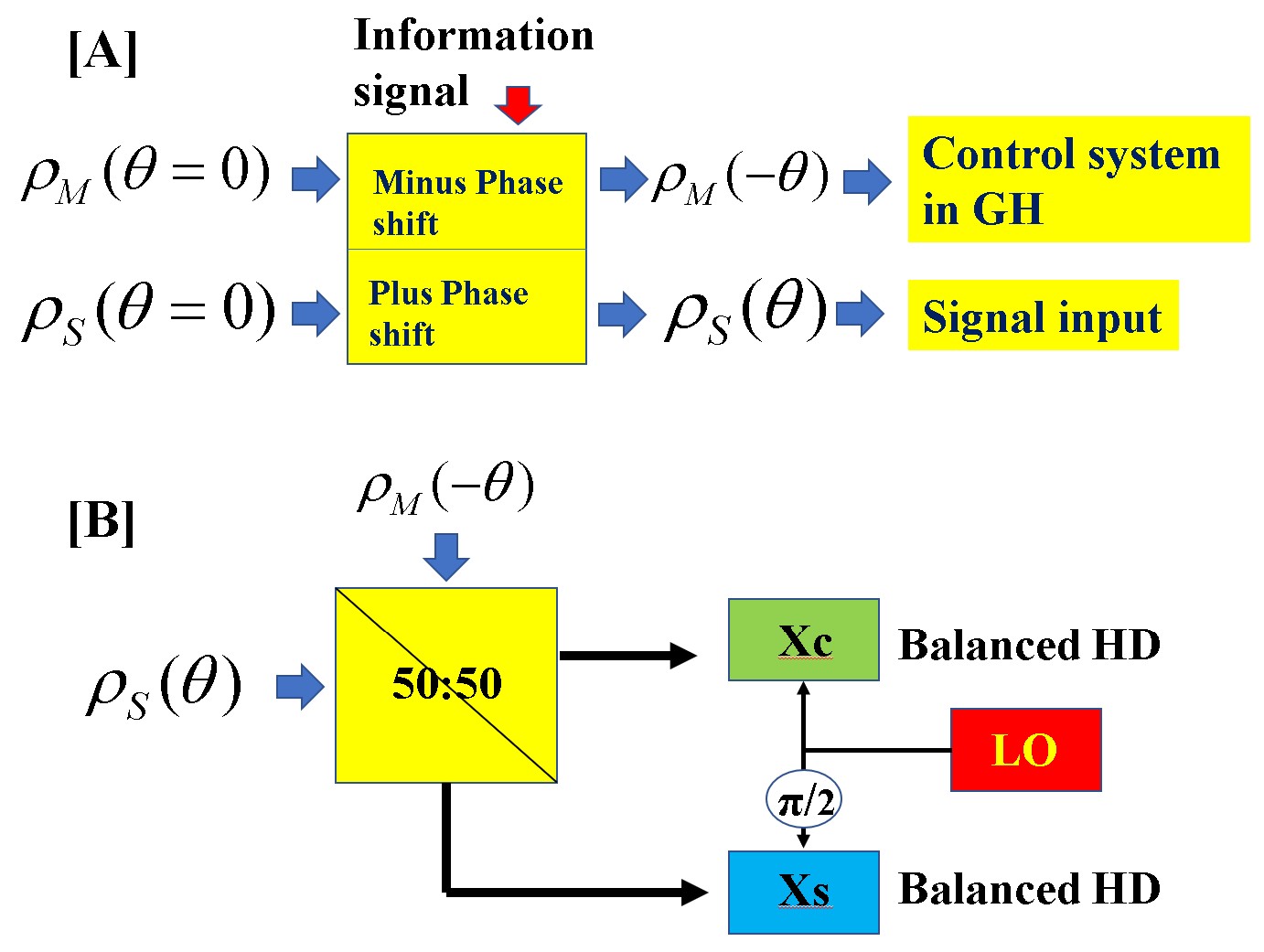}}
\caption{\textbf {An example configuration of a co-rotating quantum matched-filter receiver that combines phase-shift modulation (or encoding) 
featuring a co-rotating function with "General-dyne"—a methodology for implementing generalized heterodyne POVMs. [A] is the total scheme, 
and {B} is a scheme of the receiver.}}
\end{figure}

\subsubsection{\textbf{Specific scheme}}
The discussion thus far indicates that the Hirota–Soma scheme can be implemented through a combination of modulator adjustment and 
a general-dyne scheme. Here, we present a specific example of such a modulator.
First, let us try to use the electro-optic effect  For example, in the Pockels effect, the refractive index varies in relation to the applied voltage as follows:
\begin{equation}
\Delta n \sim \frac{1}{2}n^3 r_{eff} E
\end{equation}
where $r_{eff}$ is the effective electro-optic coefficient, which is determined by the crystal orientation, 
the polarization of the light, and the direction of the electric field.
In non-centrosymmetric crystals such as $LiNbO_2$, the sign of the Pockels effect depends on the crystal axes and the applied voltage.
By adjusting these parameters, the sign of the phase change can be inverted for the same drive voltage.
The simplest method is to define the signal voltage as V (volts). A voltage of +V (volts) is applied to the signal system, and -V (volts) to the auxiliary system.

Alternatively, another approach worth considering involves providing separate resonators for the signal and the auxiliary component, 
and using a movable mirror to move them in opposite directions.

The next challenge is to investigate methods for realizing the Hirota–Soma condition, focusing exclusively on only the receiver side 
rather than the transmitter side.

\begin{figure}
\centering{\includegraphics[width=6cm]{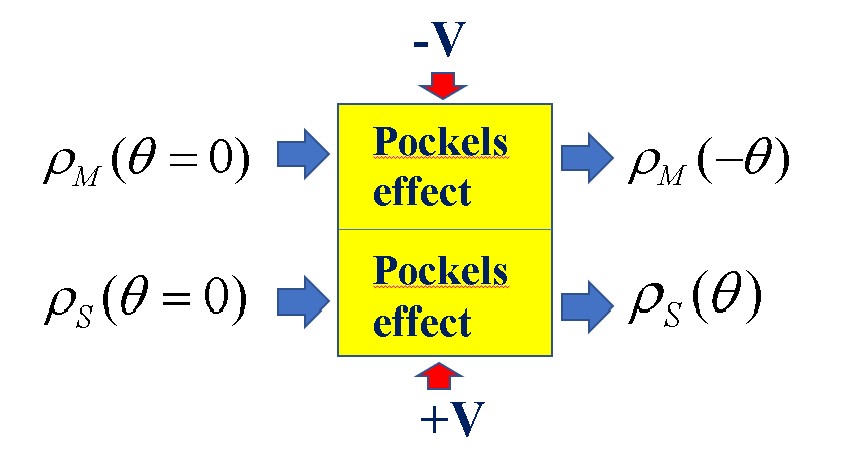}}
\caption{\textbf {An example of a phase-shift modulation or encoding method on the transmitting side. 
Two vacuum squeezed states are input into a modulator, and a negative voltage applied to an auxiliary system causes the phase shift to occur 
in the opposite direction.}}
\end{figure}

\section{ \textbf{Conclusion}}
When applying estimation theory to real-world scenarios, it is necessary to design optimal estimation methods subject to energy constraints; 
therefore, achieving the theoretical estimation limit via "one-shot" measurements is highly desirable. In our series of papers, we have proposed 
an approach to accomplish this. Specifically, this paper presents a concrete configuration for the co-rotating quantum matched-filter receiver, 
which was introduced in our previous work.

\section*{\textbf{Acknowledgement}}
The authors would like to thank F.Futami, K. Kato, K.Tanizawa, K.Nakahira and T.Usuda for their enthusiastic participation in discussions. 
Additionally, AI (Gemini, Copilot, Chat GPT of free version) was used to improve the English phrasing.

\end{document}